\documentclass[final]{agujournal2019}
\usepackage{url}
\usepackage{lineno}
\usepackage[inline]{trackchanges}
\usepackage{soul}
\usepackage{amsmath}

\draftfalse
\makeatletter
\def\@oddhead{\vbox to 0pt{\vss\centerline{\color{ltgray}\small Preprint}\vskip24pt}}
\let\@evenhead\@oddhead
\makeatother

\newcommand{\Kdec}{K\,decade$^{-1}$}
\newcommand{\perdec}{decade$^{-1}$}
\newcommand{\perK}{K$^{-1}$}

\begin{document}

\title{Relative Atlantic Warming and a La Ni\~na-Like Pacific Trend in the Post-1980 Increase in North Atlantic Hurricane Activity: A Statistical Decomposition}

\authors{Adam H. Sobel\affil{1,2}\thanks{This study was carried out with substantial assistance from the AI model Claude (Anthropic); see the Use of AI Tools section.}}
\affiliation{1}{Lamont-Doherty Earth Observatory, Columbia University, New York, NY, USA}
\affiliation{2}{Department of Applied Physics and Applied Mathematics, Columbia University, New York, NY, USA}
\correspondingauthor{Adam H. Sobel}{ahs129@columbia.edu}

\begin{keypoints}
\item Relative MDR warming and a La Ni\~na-like relative Pacific trend together statistically reproduce the post-1980 rise in Atlantic ACE.
\item Assigning their covariance to the Pacific, the Pacific trend is associated with $\sim$30\% of the ACE trend, with a 5--95\% range of 7--63\%.
\item Sensitivities fit on 1950--1979 predict 85--104\% of the post-1980 trend, supporting the Atlantic sensitivity more than the Pacific one.
\end{keypoints}

\begin{abstract}
Atlantic tropical cyclone activity has risen since 1980. We decompose this trend statistically into contributions from two relative sea surface temperature (SST) indices: Main Development Region (MDR) SST minus the tropical mean, which has risen, and Ni\~no3.4 SST minus the tropical mean, which has trended toward La Ni\~na. Sensitivities come from year-to-year covariability in quasi-Poisson regressions; each contribution is a sensitivity times a trend. Over 1980--2025 the two indices reproduce the observed accumulated cyclone energy (ACE) trend of 0.14 ln units per decade. If the covariance between the indices is assigned to the Pacific, the Pacific index contributes 31\% (5--95\%: 7--63\%), and 24--31\% across three SST datasets. Sensitivities fit on 1950--1979 predict 85--104\% of the post-1980 trend for MDR-based indices. This test mainly supports the Atlantic sensitivity; it implies a smaller Pacific contribution, about 12\%.
\end{abstract}

\section*{Plain Language Summary}
Since about 1980, Atlantic hurricane seasons have become more active. Two ocean changes may explain this. First, the part of the tropical Atlantic where most hurricanes form has warmed faster than the tropical oceans overall. Second, the eastern equatorial Pacific has warmed more slowly than the rest of the tropics, as in a weak, persistent La Ni\~na. La Ni\~na conditions are known to favor Atlantic hurricanes. We measured how strongly hurricane activity responds to each of these changes from one year to the next, and then asked how much of the long-term increase those responses explain. Together, the two changes can statistically reproduce the whole increase. Our best estimate is that the Pacific change goes with about a third of it and the Atlantic change with most of the rest, although the Pacific part is quite uncertain. The method works when tested on data it was not fitted to: relationships learned from 1950--1979 predict most of the increase after 1980. That test, however, mainly confirms the Atlantic part.

%% ------------------------------------------------------------------
\section{Introduction}

Atlantic tropical cyclone (TC) activity, measured by accumulated cyclone energy (ACE) or by hurricane counts, has risen since about 1980 \cite{goldenberg2001}. Over the same period, SST in the Atlantic Main Development Region (MDR) has warmed faster than the tropical mean. Declining anthropogenic aerosol emissions from North America and Europe are a likely cause of this relative warming, and perhaps the most important one \cite{booth2012,dunstone2013,murakami2022}.

Theory and models indicate that what matters for Atlantic TCs is local SST \emph{relative} to the tropical mean, not absolute SST. Relative SST controls potential intensity and vertical wind shear \cite{vecchi2007,swanson2008,vecchi2008whither,ramsay2011}. The Pacific matters too. El Ni\~no suppresses Atlantic activity through upper-level westerlies and increased shear \cite{gray1984}. Since 1980 the observed equatorial Pacific has trended toward a La Ni\~na-like state, a stronger zonal SST gradient. Most coupled models do not reproduce this trend \cite{seager2019}, and \citeA{sobel2023} argued that the discrepancy matters for near-term TC risk. The Climate Prediction Center now expresses ENSO as a relative index \cite<RONI;>{lheureux2024}, which removes the tropical-mean warming that would otherwise contaminate trends in Ni\~no3.4.

Here we ask how much of the post-1980 Atlantic TC trend is statistically associated with (a) relative Atlantic SST and (b) the relative Pacific trend. We use a simple statistical framework in which sensitivities come from interannual variability. The framework is checked out of sample, across Atlantic index definitions, and across three SST datasets. We take the trends in the two SST indices as given and do not try to explain what caused them.

%% ------------------------------------------------------------------
\section{Data and Methods}

\subsection{Tropical Cyclone Data}

Annual Atlantic ACE \cite{bell2000} and counts of named storms (TS), hurricanes (HU), and major hurricanes (MH) for 1950--2025 are computed from the HURDAT2 post-season best-track data \cite{landsea2013}, in the release of 23 September 2026, which includes the 2025 season. ACE is the sum of squared maximum winds at 6-hourly synoptic times for tropical and subtropical fixes of at least 34~kt. Subtropical storms are counted, and fixes on the East Pacific side of a divide along the Central American isthmus are excluded. Since 1980, the counts match the Colorado State University season tables exactly, and ACE matches to within 3\%.

\subsection{SST Indices}

Monthly ERSSTv5 \cite{huang2017} is averaged over August--October (ASO) with cos(latitude) weights over ocean points. The baseline predictors are
\begin{itemize}
\item RSST = MDR (10--20$^\circ$N, 80--20$^\circ$W) minus the tropical mean (20$^\circ$S--20$^\circ$N);
\item RN34 = Ni\~no3.4 (5$^\circ$S--5$^\circ$N, 170--120$^\circ$W) minus the same tropical mean.
\end{itemize}
RN34 is the unscaled analogue of RONI. For ASO 1980--2025 it correlates at 0.996 with CPC's published RONI. As alternative Atlantic indices, we use MDR or the basin-masked North Atlantic (0--60$^\circ$N), each referenced to one of four regions: the tropical mean, the global mean \cite<60$^\circ$S--60$^\circ$N;>{trenberth2006}, the South Atlantic 0--20$^\circ$S (30$^\circ$W--10$^\circ$E), or the South Atlantic 0--60$^\circ$S. To test sensitivity to the SST dataset, we repeat the analysis with HadISST1.1 \cite{rayner2003} and COBE-SST2 \cite{hirahara2014}, using identical regions and code.

\subsection{Attribution Framework}

For each activity metric $Y$, we fit a log-link quasi-Poisson generalized linear model \cite<cf.>{villarini2010},
\begin{equation}
\ln \mathrm{E}[Y_t] = \alpha + \beta_A\,\mathrm{RSST}_t + \beta_P\,\mathrm{RN34}_t + \delta\, t .
\label{eq:glm}
\end{equation}
ACE is not a count. For ACE the quasi-Poisson model is used as a log-link quasi-likelihood model for a nonnegative seasonal total, which assumes only that the variance is proportional to the mean \cite{mccullagh1989}; a Gamma GLM and least squares on $\ln(\mathrm{ACE})$ give similar sensitivities (Section~\ref{sec:insample}). Because the model includes the linear time term, $\beta_A$ and $\beta_P$ come from detrended covariability, not from the coincident trends. Fitting explicitly detrended predictors gives identical coefficients. The contribution of predictor $X$ to the trend in $\ln Y$ is $\beta_X\,\mathrm{d}X/\mathrm{d}t$. We compare it with the observed trend from a Poisson regression of $Y$ on year. We express contributions as shares of the observed trend. Uncertainty is estimated with a moving-block bootstrap over years \cite<block length 5, 2000 resamples;>{kunsch1989}; we report 5--95\% ranges of each contribution divided by the observed trend, and give the range of the observed trend separately. Block lengths of 3, 7, and 10 years give nearly the same ranges.

The two predictors are correlated, because both are referenced to the tropical mean: El Ni\~no warms the tropical mean and so lowers RSST. The detrended correlation of RSST with RN34 is $-0.51$. The joint contributions $\beta_A\,\mathrm{d}\mathrm{RSST}/\mathrm{d}t$ and $\beta_P\,\mathrm{d}\mathrm{RN34}/\mathrm{d}t$ therefore depend on how the shared variance is divided. We split the explained trend into two non-overlapping parts,
\begin{equation}
\underbrace{\beta_A\left(\frac{\mathrm{d}\mathrm{RSST}}{\mathrm{d}t} - \gamma\,\frac{\mathrm{d}\mathrm{RN34}}{\mathrm{d}t}\right)}_{\text{Atlantic (net)}}
+ \underbrace{\left(\beta_P + \beta_A\,\gamma\right)\frac{\mathrm{d}\mathrm{RN34}}{\mathrm{d}t}}_{\text{Pacific (total)}} ,
\label{eq:mediation}
\end{equation}
where $\gamma$ is the detrended regression slope of RSST on RN34. The Pacific total includes the direct effect of RN34 and the part of the RSST trend that covaries with RN34. Its coefficient $\beta_P + \beta_A\gamma$ equals the coefficient $\beta_P^{\mathrm{alone}}$ from a regression on RN34 and time alone, exactly for least squares and approximately for the GLM. The two parts sum to the joint contributions, and adding the fitted time term $\delta$ approximately recovers the observed trend. Assigning the shared covariance to the Pacific is an assumption. It is plausible on interannual time scales, when ENSO changes the tropical-mean temperature, but we cannot test it for multidecadal trends. We therefore also report the direct contribution $\beta_P\,\mathrm{d}\mathrm{RN34}/\mathrm{d}t$, which assigns the shared covariance to the Atlantic instead.

\subsection{Out-of-Sample Test}

The central assumption is that interannual sensitivities also apply to multidecadal trends. To test it, we fit the sensitivities on 1950--1979 and multiply them by the 1980--2025 predictor trends (``forward''). We also do the reverse: fit on 1980--2025 and hindcast 1950--1979. Only the predictor terms are used; the fitted time term is not carried from one period to the other. Uncertainty comes from independent block bootstraps of each period.

%% ------------------------------------------------------------------
\section{Results}

\subsection{In-Sample Decomposition, 1980--2025}
\label{sec:insample}

\begin{figure}[t]
\centering
\includegraphics[width=\textwidth]{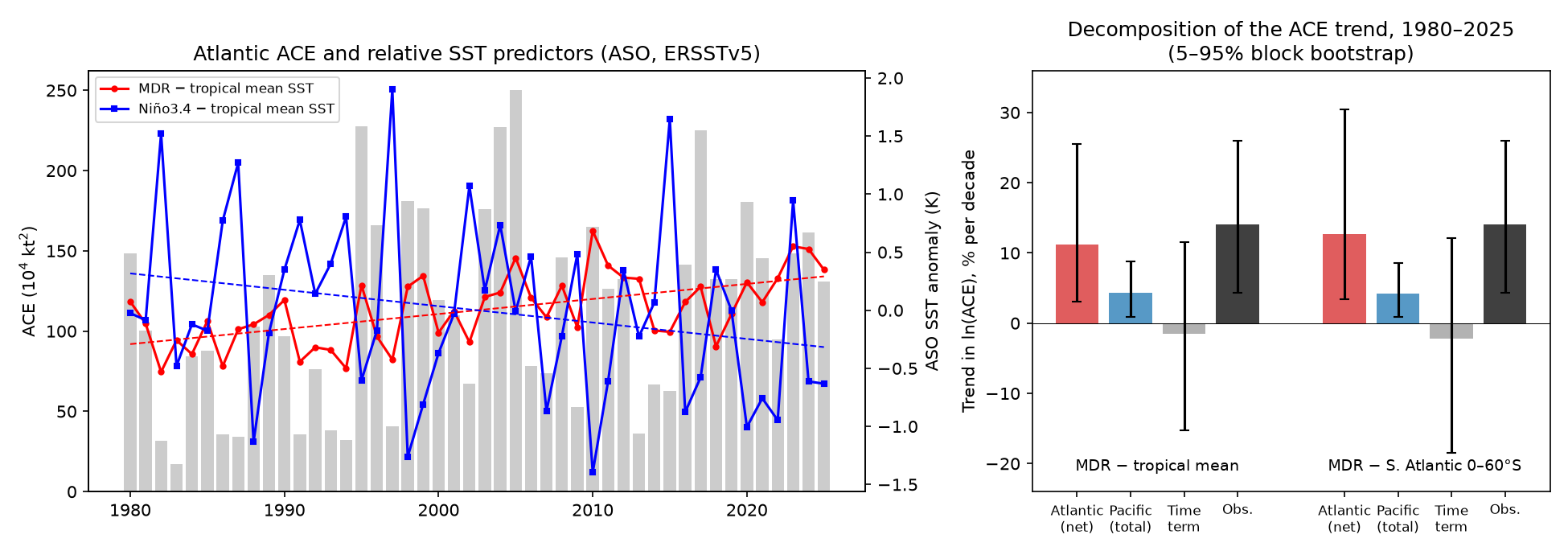}
\caption{(a) Atlantic ACE (bars), ASO MDR $-$ tropical-mean SST (red), and Ni\~no3.4 $-$ tropical-mean SST (blue), 1980--2025, with linear trends (dashed). (b) Non-overlapping decomposition of the 1980--2025 $\ln(\mathrm{ACE})$ trend (equation~\ref{eq:mediation}): the Atlantic contribution net of the Pacific-related part of the Atlantic index, the Pacific total (direct plus via the Atlantic index), and the fitted time term, compared with the observed trend. Left: MDR $-$ tropical mean; right: MDR $-$ South Atlantic 0--60$^\circ$S. Whiskers are 5--95\% block-bootstrap ranges and include uncertainty in both the sensitivities and the predictor trends. ERSSTv5.}
\label{fig:attribution}
\end{figure}

Over 1980--2025, RSST rose by $+0.130$~\Kdec{} and RN34 fell by $-0.141$~\Kdec{}, i.e., toward La Ni\~na (Figure~\ref{fig:attribution}a). $\ln(\mathrm{ACE})$ increased by 0.140~\perdec{} (5--95\%: 0.041--0.257), about 15\% per decade. The ACE sensitivities are $\beta_A = 1.06$~\perK{} and $\beta_P = -0.13$~\perK{}. The joint contributions are 98\% of the observed trend for RSST and 13\% for RN34, and the fitted time term is $-11$\%, so the two predictors slightly over-explain the trend. Splitting the explained trend with equation~\ref{eq:mediation} gives 80\% (5--95\%: 22--182\%) for the Atlantic net of the Pacific and 31\% (7--63\%) for the Pacific total (Figure~\ref{fig:attribution}b). The Pacific total is positive in 98\% of bootstrap resamples, but its size is poorly constrained. The hurricane trend is similarly well explained (109\% / 21\%), the major-hurricane trend less so (62\% / 15\%), and the named-storm trend only about half (48\% / 6\%). The named-storm shortfall is consistent with improved detection of short-lived, weak storms \cite{landsea2007,vecchi2008knutson}.

The ACE result is robust to using JASO instead of ASO (76\% / 12\%), a 30$^\circ$S--30$^\circ$N tropical mean (87\% / 18\%), and CPC's RONI in place of RN34 (98\% / 13\%). It is also robust to the estimator and the detrending method. A Gamma GLM with a log link gives $\beta_A = 1.15$ and $\beta_P = -0.19$~\perK{}, and least squares on $\ln(\mathrm{ACE})$ gives 1.17 and $-0.17$~\perK{}. High-pass filtering, first differencing, or OLS on detrended $\ln(\mathrm{ACE})$ give $\beta_A$ from 1.02 to 1.36~\perK{}. The Pacific share grows with later start years, from 5\% (1970--2025) to 19\% (1985--2025), as the La Ni\~na-like trend strengthens. Ending the record in 2020 instead of 2025 lowers the baseline split to 76\% / 9\%, because 2021--2025 includes record MDR warmth and persistent La Ni\~na conditions.

\subsection{Dependence on the Atlantic Index}

The direct Pacific share depends strongly on how relative Atlantic SST is defined (Table~\ref{tab:indices}). When RN34 is the only predictor, its coefficient is $-0.30$~\perK{}, more than twice the joint estimate. Part of the ENSO signal is carried by MDR $-$ tropical mean, because the two share the tropical-mean reference ($\gamma = -0.17$). With MDR $-$ South Atlantic 0--20$^\circ$S, which is weakly and positively correlated with RN34, $\beta_P$ stays near $-0.33$~\perK{} and the direct Pacific share rises to 33\%.

The Pacific total (equation~\ref{eq:mediation}) is 30--31\% for all eight Atlantic indices (Table~\ref{tab:indices}). This invariance follows from the decomposition rather than being independent evidence of robustness: the Pacific total is $\beta_P^{\mathrm{alone}}$ times the RN34 trend, and neither depends on the Atlantic index. Its bootstrap range is wide, about 6--64\% for every index. The direct share (10--34\%) tracks how correlated each Atlantic index is with RN34 ($-0.66$ to $+0.18$). The Atlantic share net of the Pacific ranges from 55\% to 125\% across indices, and its bootstrap ranges are also wide (22--182\% for the baseline). The fitted time term ranges from $-47$\% to $+18$\%.

\begin{table}[t]
\caption{Decomposition of the 1980--2025 ACE trend (ERSSTv5, ASO) by Atlantic index, as shares of the observed trend. RN34 = Ni\~no3.4 $-$ 20$^\circ$S--20$^\circ$N throughout. ``Atl.\ net'' and ``Pac.\ total'' are the non-overlapping parts of equation~\ref{eq:mediation}; with the time term $\delta$ they sum to about 100\%. ``Pac.\ direct'' is $\beta_P\,\mathrm{d}\mathrm{RN34}/\mathrm{d}t$ from the joint fit. Brackets are 5--95\% block-bootstrap ranges. OOS = predicted/observed ACE trend, fitting on 1950--1979 and predicting 1980--2025 (fwd), or the reverse (rev).}
\label{tab:indices}
\centering
\footnotesize
\setlength{\tabcolsep}{3pt}
\begin{tabular}{l l c c c c c c c}
\hline
Atlantic & Reference & $\beta_A$ (\perK) & Detr.\ corr. & Atl.\ net & Pac.\ & Pac.\ total & Time & OOS \\
region & & & with RN34 & [5--95\%] & direct & [5--95\%] & term & fwd / rev \\
\hline
MDR & 20$^\circ$S--20$^\circ$N & $1.06 \pm 0.28$ & $-0.51$ & 80\% [22, 182] & 13\% & 31\% [7, 63] & $-11$\% & 85 / 77\% \\
MDR & 60$^\circ$S--60$^\circ$N & $1.05 \pm 0.27$ & $-0.27$ & 66\% [16, 163] & 22\% & 31\% [6, 62] & 5\% & 77 / 66\% \\
MDR & S.\ Atl.\ 0--20$^\circ$S & $0.47 \pm 0.19$ & $+0.15$ & 55\% [9, 114] & 33\% & 30\% [6, 63] & 18\% & 53 / 46\% \\
MDR & S.\ Atl.\ 0--60$^\circ$S & $0.78 \pm 0.23$ & $-0.05$ & 90\% [24, 217] & 29\% & 30\% [6, 61] & $-16$\% & 104 / 102\% \\
N.\ Atl.\ 0--60$^\circ$N & 20$^\circ$S--20$^\circ$N & $1.24 \pm 0.44$ & $-0.66$ & 102\% [24, 231] & 10\% & 31\% [7, 64] & $-32$\% & 14 / 93\% \\
N.\ Atl.\ 0--60$^\circ$N & 60$^\circ$S--60$^\circ$N & $1.57 \pm 0.45$ & $-0.42$ & 110\% [38, 223] & 18\% & 31\% [7, 63] & $-35$\% & 4 / 102\% \\
N.\ Atl.\ 0--60$^\circ$N & S.\ Atl.\ 0--20$^\circ$S & $0.48 \pm 0.25$ & $+0.18$ & 59\% [2, 115] & 34\% & 30\% [6, 63] & 14\% & 36 / 48\% \\
N.\ Atl.\ 0--60$^\circ$N & S.\ Atl.\ 0--60$^\circ$S & $1.03 \pm 0.36$ & $-0.07$ & 125\% [28, 255] & 29\% & 31\% [7, 62] & $-47$\% & 66 / 135\% \\
\hline
\end{tabular}
\end{table}

\subsection{Out-of-Sample Prediction}

Forward prediction is a stringent test, because the two periods have trends of opposite sign. Over 1950--1979, RSST fell ($-0.165$~\Kdec{}) while RN34 had almost no trend. Sensitivities fit on 1950--1979 ($\beta_A = 0.94 \pm 0.44$, $\beta_P = 0.01 \pm 0.13$~\perK{}) predict a 1980--2025 $\ln(\mathrm{ACE})$ trend of $+0.119$~\perdec{} (5--95\%: 0.069--0.259) against an observed $+0.140$, or 85\%. Reverse hindcasting recovers 77\% of the observed 1950--1979 decline ($-0.176$ vs.\ $-0.229$~\perdec{}). Hurricanes and major hurricanes are predicted within uncertainty in both directions. Named storms are not: the forward prediction is 0.00 against an observed $+0.17$~\perdec{}, again pointing to changes in detection rather than climate.

This test mainly checks the Atlantic sensitivity. In the joint fit to 1950--1979 the Pacific coefficient is near zero, so the direct Pacific term contributes $-1$\% of the forward prediction; nearly all of it comes from RSST. The regression on RN34 and time alone gives $\beta_P^{\mathrm{alone}} = -0.12$~\perK{} for 1950--1979, compared with $-0.30$~\perK{} for 1980--2025. Applied to the post-1980 RN34 trend, the 1950--1979 value implies a Pacific total of 12\% rather than 31\%. The out-of-sample test therefore supports a positive Pacific contribution, but a smaller one than the in-sample estimate, which rests on post-1980 data.

Two indices behave differently out of sample (Table~\ref{tab:indices}). MDR $-$ South Atlantic 0--60$^\circ$S is the most stable. It is nearly uncorrelated with RN34 ($-0.05$), its $\beta_A$ barely changes between periods (0.75 vs.\ 0.78~\perK{}), and it predicts 104\% (forward) and 102\% (reverse) of the ACE trend. Its in-sample split is 90\% Atlantic (net) and 30\% Pacific (total). Whole-North-Atlantic (0--60$^\circ$N) indices fail the forward test, recovering only 4--66\% of the trend, because their pre-1980 sensitivity is near zero. This holds even for 0--30$^\circ$N alone. Among the indices tested, MDR-based indices carry the most stable interannual TC signal. Basin-wide indices fit the recent trend well in sample, but out of sample they do not.

\subsection{SST-Dataset Dependence}

The Atlantic side of the attribution is consistent across datasets (Table~\ref{tab:datasets}). The 1980--2025 RSST trend is 0.128--0.139~\Kdec{}, $\beta_A$ is 0.94--1.06~\perK{}, and both the baseline index and MDR $-$ South Atlantic 0--60$^\circ$S pass the forward test in all three datasets (82--113\%). The Pacific side differs more. HadISST's tropical mean warms less after 1980 ($+0.094$~\Kdec{}, vs.\ $+0.118$ for ERSSTv5 and $+0.130$ for COBE-SST2), which weakens its relative Ni\~no3.4 trend to $-0.110$~\Kdec{}. The Pacific total is accordingly 24--25\% with HadISST, compared with 30--31\% with ERSSTv5 and COBE-SST2, and its 5--95\% range reaches zero (0--52\%). In all three datasets, the 1950--1979 sensitivity implies a much smaller Pacific total (9--13\%). Over 1950--2025 the ordering reverses: HadISST and COBE-SST2 are both more La Ni\~na-like than ERSSTv5. The 1950--1979 hindcast is weakest with COBE-SST2 (52\% for the baseline index).

\begin{table}[t]
\caption{Sensitivity of the ACE decomposition to the SST dataset (1980--2025 unless stated otherwise). Trends in \Kdec.}
\label{tab:datasets}
\centering
\footnotesize
\setlength{\tabcolsep}{4pt}
\begin{tabular}{p{4.7cm} c c c}
\hline
 & ERSSTv5 & HadISST1.1 & COBE-SST2 \\
\hline
RN34 trend, 1980--2025 / 1950--2025 & $-0.141$ / $-0.049$ & $-0.110$ / $-0.065$ & $-0.140$ / $-0.064$ \\
RSST trend & $+0.130$ & $+0.128$ & $+0.139$ \\
$\beta_A$ / $\beta_P$ ($\beta_P$ alone), \perK & 1.06 / $-0.13$ ($-0.30$) & 1.01 / $-0.16$ ($-0.31$) & 0.94 / $-0.14$ ($-0.30$) \\
Baseline: Atl.\ net / Pac.\ direct / Pac.\ total & 80 / 13 / 31\% & 80 / 13 / 24\% & 76 / 14 / 31\% \\
Baseline: Pac.\ total, 5--95\% range & 7--63\% & 0--52\% & 4--60\% \\
MDR $-$ S.\ Atl.\ 0--60$^\circ$S: Atl.\ net / Pac.\ total & 90 / 30\% & 89 / 24\% & 100 / 31\% \\
Pac.\ total, all eight indices & 30--31\% & 24--25\% & 30--31\% \\
Pac.\ total implied by 1950--1979 fit & 12\% & 9\% & 13\% \\
OOS fwd / rev, baseline & 85 / 77\% & 100 / 74\% & 106 / 52\% \\
OOS fwd / rev, MDR $-$ S.\ Atl.\ 0--60$^\circ$S & 104 / 102\% & 82 / 90\% & 113 / 71\% \\
\hline
\end{tabular}
\end{table}

%% ------------------------------------------------------------------
\section{Discussion and Conclusions}

Statistically, relative MDR warming together with a La Ni\~na-like trend in the relative equatorial Pacific reproduces the post-1980 increase in Atlantic ACE. If the covariance between the two indices is assigned to the Pacific, the Pacific trend is associated with about 30\% of the increase (5--95\%: 7--63\%; 24--31\% across datasets), and relative Atlantic warming net of the Pacific with about 80\%, offset by a small negative residual trend. The Atlantic contribution is poorly constrained in magnitude but robustly positive. The framework is not merely a fit to coincident trends. Interannual sensitivities from 1950--1979, a period with opposite-signed trends, predict most of the post-1980 increase, and with the MDR $-$ South Atlantic 0--60$^\circ$S index they predict all of it. That test constrains the Atlantic sensitivity much better than the Pacific one.

The results bear on three issues. First, they support the relative-SST view of Atlantic TC activity, with a refinement: among the indices tested, only MDR-based indices show a TC sensitivity that is stable across periods, whereas basin-wide North Atlantic indices do not. Second, about a third of the recent Atlantic increase is tied to a Pacific trend that most coupled models do not simulate \cite{seager2019,sobel2023}. Third, the Pacific contribution is the less certain part: its sensitivity was weaker before 1980, and the 1950--1979 sensitivity implies a Pacific share of about 12\% rather than 30\%.

The framework has limitations. Attributions to statistical predictors are not causal. The indirect Pacific path assumes that the Pacific drives the RN34--RSST covariance, which pacemaker experiments could test. The HURDAT2 record contains inhomogeneities, which matter most for named-storm counts. The SST indices are for the same season as the TC activity. Cooling by the storms themselves would bias $\beta_A$ low, but same-season SST anomalies can also reflect atmospheric conditions that directly favor TCs, as in the Atlantic Meridional Mode \cite{vimont2007,kossin2007}; predictors from earlier in the year would help separate the two. Finally, we have not addressed what caused the trends in the two SST indices; that is a separate question. Even so, the present results suggest a simple decomposition of the post-1980 increase in Atlantic ACE: if the covariance between the indices is Pacific-driven, about a third of the increase is associated with the Pacific and most of the remainder with relative MDR warming.

%% ------------------------------------------------------------------
\section*{Open Research Section}
HURDAT2 is available from the NOAA National Hurricane Center (\url{https://www.nhc.noaa.gov/data/hurdat/}; file \path{hurdat2-1851-2025-092326.txt}). ERSSTv5 and COBE-SST2 were obtained from the NOAA PSL THREDDS server (\url{https://psl.noaa.gov/data/gridded/}). HadISST1.1 is available from the Met Office Hadley Centre (\url{https://www.metoffice.gov.uk/hadobs/hadisst/}). CPC RONI is available from the NOAA Climate Prediction Center. The analysis code (\texttt{tcattr}), including source URLs and checksums of all inputs, is available at \url{https://github.com/ahs129/atlantic_tc_attribution} and archived on Zenodo (\url{https://doi.org/10.5281/zenodo.24759806}).

\section*{Use of AI Tools}
The author posed the research question and the hypothesis that the post-1980 increase reflects both relative Atlantic warming and a La Ni\~na-like Pacific trend, decided the scope and framing of the paper, and directed the analysis and revisions. Claude (Anthropic), an AI model used through the Claude Code software, wrote the analysis code (data retrieval and processing, the regression, decomposition, bootstrap and out-of-sample calculations), ran the analyses, made the figures and tables, and wrote the first draft of the manuscript and its revisions. A draft was reviewed by ChatGPT (OpenAI), acting as a peer reviewer; the revisions made in response include the non-overlapping decomposition, the uncertainty range on the Pacific contribution, and the alternative-estimator and block-length checks. The author reviewed the results and the text and takes full responsibility for the content of this paper.

\section*{Conflict of Interest Disclosure}
AHS receives research funding from Aon, a reinsurance broker. Aon had no role in the design, analysis or interpretation of this study.

\acknowledgments
AHS acknowledges funding from the National Science Foundation, Department of Energy, and Aon. We thank ChatGPT (OpenAI) for a review of an earlier draft.

\bibliography{references}

\end{document}